\documentclass[journal]{IEEEtran}
\usepackage{amsmath,amsfonts}
\usepackage{algorithm,algorithmic}
\usepackage{amssymb}
\usepackage{multirow}
\usepackage{array}
\usepackage[caption=false,font=footnotesize,labelfont=rm,textfont=rm]{subfig}
\usepackage{textcomp}
\usepackage{stfloats}
\usepackage{url}
\usepackage{verbatim}
\usepackage{graphicx}
\usepackage{cite}
\usepackage{balance}
\usepackage[T1]{fontenc}
\usepackage{hyperref}
\usepackage{booktabs}
\usepackage{cleveref}
\usepackage{threeparttable}
\usepackage{svg}
\usepackage{amsthm}
\usepackage{xcolor}
\newtheorem{definition}{Definition}
\newtheorem{proposition}{Proposition}

\newtheorem{theorem}{Theorem}

\usepackage{siunitx}

\begin{document}
\title{{\huge Recovering Secure AC Operating Points for Operational\\
Simulation in Large-Scale Power Systems}}
\author{Min~Yang,~\IEEEmembership{Graduate~Student~Member,~IEEE,}
    Jiaxin~Wang,~\IEEEmembership{Graduate~Student~Member,~IEEE,}
    Xiao~Cai,~\IEEEmembership{Member,~IEEE,}
    Runpu~Tang,
   Ning~Zhang,~\IEEEmembership{Senior~Member,~IEEE}
   and Chongqing~Kang,~\IEEEmembership{Fellow,~IEEE}
  {
    \scriptsize 
    \thanks{
Min Yang, Jiaxin Wang, Xiao Cai, Runpu Tang, Ning Zhang and Chongqing Kang are with the State Key Laboratory of Power Systems, Department of Electrical Engineering, Tsinghua University, Beijing 100084, China.
(email: \href{ym24@mails.tsinghua.edu.cn}{ym24@mails.tsinghua.edu.cn};
\href{jiaxinwangthu@gmail.com}{jiaxinwangthu@gmail.com};
\href{caix20@mails.tsinghua.edu.cn}{caix20@mails.tsinghua.edu.cn};
\href{trp22@mails.tsinghua.edu.cn}{trp22@mails.tsinghua.edu.cn};
\href{ningzhang@tsinghua.edu.cn}{ningzhang@tsinghua.edu.cn};
\href{cqkang@tsinghua.edu.cn}{cqkang@tsinghua.edu.cn}).
    }
  }
}

\maketitle
\begin{abstract}
A comprehensive analysis of operational simulation for large-scale power systems is fundamentally grounded in operating points that satisfy both power flow equations and security constraints. As renewable penetration increases, operating patterns become increasingly complex and diversified, significantly complicating the efficient acquisition of solutions that are simultaneously AC-feasible and operationally valid.
Such operating points are referred to as secure AC operating points.
To efficiently obtain secure AC operating points, this paper proposes a two-stage recovery framework.
In stage I, an AC-feasibility recovery (AFR) problem is formulated and solved to convert the original DC-based solutions into AC-feasible operating points.
In stage II, a secure-region recovery (SRR) model is developed to steer the AC-feasible solutions obtained in stage I back into the admissible operating region by evolving them within the power flow manifold.
By introducing Riemannian descent directions and projected Newton retraction, the proposed two-stage method is theoretically supported by a rigorous descent guarantee.
In addition, extensive numerical experiments are conducted on test systems ranging from 24 to 3012 buses, which demonstrate the effectiveness and computational efficiency of the proposed method.
\end{abstract}


\section{Introduction}
\IEEEPARstart{O}{perational} simulation serves as a critical tool for validating the feasibility of power system planning schemes, and it requires secure AC operating points as the basis for steady-state and dynamic stability assessments \cite{EU-SOGL2017, ENTSOE-TYNDP2024, DOE_NTP_Chapter4_2024,221241,9123531}. In this paper, a secure AC operating point refers to an operating state that satisfies both the power flow equations and security constraints. Existing approaches for obtaining secure AC operating points can be broadly classified into two categories: 
1) \emph{embedded AC modeling}, which incorporates the nonlinear AC power-flow equations directly into the operational simulation model; and 
2) \emph{experience-based recovery}, which constructs secure AC operating points from DC solutions using historical patterns and experience.
However, as renewable penetration increases, the uncertainty and variability of renewable injections lead to a large number of operating scenarios that must be assessed \cite{10716464}. The embedded AC modeling approach requires solving large-scale nonconvex programs and thus incurs prohibitive computational burdens when applied to such large scenario sets. Meanwhile, experience-based recovery may fail to produce secure AC operating points for uncommon or atypical scenarios. Therefore, under high renewable penetration, robust and efficient methods for obtaining secure AC operating points for operational simulations remain an open challenge, which this paper aims to address.

As discussed above, the main challenge of the embedded-AC approach is its computational efficiency, as it yields large-scale nonconvex programs.  To alleviate this difficulty, numerous approximate power flow formulations have been proposed, most of which fall into two categories: linearization and convex relaxation. Linearized power flow models replace the nonlinear relationships with linear constraints by introducing suitably chosen decision variables such as $v$, $v^2$, or $\ln v$ \cite{yuan2016novel, yang2017linearized, li2017approximate}, and these methods have been widely adopted \cite{wang2023dynamic,yi2023real,fatemi2014introducing}. Convex relaxation techniques, such as semidefinite \cite{bai2008semidefinite} and second-order cone programming \cite{jabr2006radial,jabr2008optimal}, further transform the original nonconvex model into a convex one that can be solved reliably with commercial solvers. Nonetheless, both linearization and relaxation inevitably introduce modeling errors; consequently, the resulting operating points generally satisfy security constraints but do not satisfy the nonlinear power flow equations.

In practice, the experience-based recovery approach relies heavily on empirical procedures developed by grid operators \cite{fang2021ac, DOE_NTP_Chapter4_2024}. In the Pennsylvania-New Jersey-Maryland (PJM) area, operators first supplement reactive power and voltage using historical patterns or manual judgment \cite{ademola2022automated} and then perform AC power flow calculations. However, when these empirical estimates are inaccurate, the resulting operating points can exhibit numerous constraint violations or even lead to nonconvergence. Similarly, the Electric Reliability Council of Texas (ERCOT) has adopted out-of-market corrections to alleviate such violations \cite{Abdullah2015Role}, for instance, by activating additional reactive compensation devices to relieve reactive power shortages \cite{ENTSOE-TYNDP2024} or redispatching a subset of generators based on power transfer distribution factors (PTDFs) to alleviate line flow congestion. In several stressed operating conditions, however, secure AC operating points can only be obtained by explicitly solving nonconvex optimization models. Overall, both manual adjustments and repeated nonconvex model solving are time-consuming and unsuitable for operational simulations of large-scale grids, especially under diversified operating patterns.

Several research efforts have proposed more systematic methods for recovering secure AC operating points \cite{VENZKE2020106480}. One line of research augments convex relaxation formulations with penalty terms in the objective function, but the performance of these methods is susceptible to the choice of penalty weights, which is difficult to tune in practice \cite{Madani2015Convex,7065336,7880545}. Another approach tightens security constraints on violations and redispatch at the cost of overly conservative solutions \cite{yang2016optimal}. Heuristic adjustment schemes that slightly redispatch selected generators based on remaining capacity and generator shift distribution factors can partially address branch flow congestion \cite{fang2021ac}. However, reactive power and voltage violations are typically left unresolved. A further line of research formulates recovery in a state-estimation-like framework \cite{10156521}. However, it requires repeatedly solving nonconvex optimal power flow problems as benchmarks and involves laborious tuning of weighting parameters. 

In summary, existing approaches each exhibit several limitations: the embedded-AC approach leads to large-scale nonconvex programs with high computational cost; linearized or relaxed models improve tractability and typically enforce security constraints, yet the resulting solutions deviate from power flow equations; and experience-based recovery methods may still encounter security violations under stressed operating conditions. Consequently, efficiently obtaining secure AC operating points remains a nontrivial problem, particularly for large-scale systems and high renewable penetration.

This paper proposes a two-stage algorithm to recover secure AC operating points for operational simulation. First, an AC-feasibility recovery (AFR) model formulates and solves an optimization problem to convert the given DC solutions to AC-feasible operating points that satisfy the nonlinear AC power flow equations. Second, a secure-region recovery (SRR) model adopts a Riemannian-optimization-based recovery procedure to adjust violating operating points on the power flow manifold and drive them back into the security region, thereby obtaining secure AC operating points.

The contributions of this paper are summarized as follows.
\begin{itemize}
  \item We propose a framework that decomposes the difficult task of directly obtaining secure AC operating points into two coordinated recovery steps: first recovering AC feasibility, and then enforcing operational security. This decomposition significantly improves convergence behavior and computational efficiency.
  \item The AC-feasibility recovery model formulates a linear programming problem that can be solved efficiently to convert the given DC solutions to AC-feasible operating points that satisfy the power flow equations.
  \item The secure-region recovery model drives violating operating points back into the security region to obtain secure AC operating points. Based on Riemannian descent directions and a valid retraction, we establish a rigorous descent guarantee for the iterative process. 
\end{itemize}

The remainder of this paper is organized as follows. Section~II introduces the notation, formulates the problem, and presents the overall two-stage framework. Section~III proposes the AFR approach and its speedup improvements for efficiently recovering AC-feasible operating points. Section~IV introduces the SRR model, which aims to eliminate the remaining security violations and obtain secure AC operating points.
In Section~V, the effectiveness of the proposed model is verified through case studies, and the results are discussed.
Finally, Section~VI concludes this article.

\section{Problem Statement and Framework}
\subsection{Notation Convention}
We first introduce the notation used throughout this paper. $\mathbb{R}$ denotes the set of real numbers and $\mathbb{C}$ denotes the set of complex numbers.
For sets, $\in$ denotes set membership, $\subseteq$ denotes set inclusion, $\cap$ denotes intersection, and $\setminus$ denotes set difference.
For a vector $v$, $\|v\|_2$ denotes the 2-norm of the vector $v$.
$v_i$ denotes the $i$-th entry of vector $v$.
$I_n$ denotes the $n \times n$ identity matrix.
$C^2$ denotes the space of twice continuously differentiable functions.
For a smooth function $f: \mathbb{R}^d \to \mathbb{R}^k$, $Df_x$ denotes the Jacobian matrix (first derivative) of $f$ at the point $x$.
$D^2f_x$ denotes the Hessian operator (second derivative) of $f$ at the point $x$.
For a function $f: \mathcal{M} \to \mathbb{R}$ defined on a manifold $\mathcal{M}$, $\nabla_x f$ denotes the Euclidean gradient of $f$ at $x \in \mathcal{M}$.
$\mathrm{grad}_x f$ denotes the Riemannian gradient of $f$ at $x \in \mathcal{M}$.
$\mathrm{T}_x \mathcal{M}$ denotes the tangent space of the manifold $\mathcal{M}$ at the point $x$.
$\ker A$ denotes the kernel (null space) of matrix $A$.
$\mathrm{proj}_V$ denotes the orthogonal projection onto the subspace $V$.
$\mathrm{id}_V$ denotes the identity operator in the space $V$.
$\langle \cdot, \cdot \rangle$ denotes the inner product.
$(\cdot)_+$ denotes the componentwise positive-part operator, defined by $(a)_+=\max\{a,0\}$ for each component.
$\mathrm{Re}(\cdot)$ and $\mathrm{Im}(\cdot)$ denote the real and imaginary parts of a complex number or matrix.
For power systems, $G$ and $B$ denote the real and imaginary parts of the admittance matrix $Y$, respectively, where $G_{ij} = \mathrm{Re}(Y_{ij})$ and $B_{ij} = \mathrm{Im}(Y_{ij})$.
$g_{ij}$ and $b_{ij}$ denote the conductance and susceptance of branch $(i,j)$, respectively.
Additional notations will be introduced as needed.

\subsection{Problem Statement}
We consider the recovery setting where DC power flow solutions are given in advance. The objective of the recovery is security-oriented. The recovered secure AC operating points should preserve the original DC active power dispatch as much as possible, and the optimality requirement is intentionally relaxed.

The core problem addressed in this paper is to recover given DC power flow solutions into secure AC operating points that simultaneously satisfy the power flow equations and security constraints. For a power system with $n$ buses, the DC power flow solutions are represented as
\begin{equation}
 x^{\text{dc}}:= {\begin{bmatrix} p, \theta \end{bmatrix}}^\mathrm{T} \in \mathbb{R}^{2n}.
\end{equation} 
The desired recovery target is a secure AC operating point, expressed as
\begin{equation}
 x:={\begin{bmatrix}v, \theta, p, q \end{bmatrix}}^\mathrm{T} \in \mathbb{R}^{4n}, \label{state}
\end{equation}
where $v, \theta, p, q\in \mathbb{R}^{n}$ denote the bus-level state variables.

The laws of Kirchhoff and Ohm govern the relationships between nodal power injections and voltage phasors, as expressed by the well-known AC power flow equations. Explicitly, these equations can be written in real and imaginary components, respectively, as
\begin{subequations} \label{pf_expanded}
 \begin{align}
  &F(x) :=(p,q)-\Phi(v,\theta)=0,\label{pf_eq}\\
 \Phi(v, \theta) &= \begin{bmatrix}
 \left(\sum_{k=1}^{n} v_i v_k \left[G_{ik} \chi_{ik} + B_{ik} \sigma_{ik}\right]\right)_{i=1}^{n} \\[2pt]
 \left(\sum_{k=1}^{n} v_i v_k \left[G_{ik} \sigma_{ik} - B_{ik} \chi_{ik}\right]\right)_{i=1}^{n}
 \end{bmatrix}, \label{phi}
\end{align}
\end{subequations}
where $\chi_{ik} := \cos\theta_{ik}$, $\sigma_{ik} := \sin\theta_{ik}$, and $\theta_{ik}:=\theta_i-\theta_k$ denotes the voltage angle difference between buses $i$ and $k$. 

The set of all $x=(v, \theta, p ,q)^\mathrm{T}$ satisfying the power flow equations in (\ref{pf_expanded}) forms a smooth manifold called the power flow manifold $\mathcal{M}_{\mathrm{PF}}$. To formalize this, we first recall the definition of a smooth manifold \cite{11173941}.
\begin{definition}[Manifold]\label{def:manifold}
A subset $\mathcal{M} \subseteq \mathbb{R}^d$ is a smooth manifold if there exists a function 
$\varphi : \mathbb{R}^d \to \mathbb{R}^k$ with $\mathcal{M} = \mathrm{ker}\,\varphi$
and $\varphi$ is $C^2$ smooth with surjective derivative (Jacobian) $D\varphi_x$ at all $x \in \mathcal{M}$. 
The dimension of $\mathcal{M}$ is $d-k$. 
\end{definition}

From Definition \ref{def:manifold}, the set $\mathcal{M}_{\mathrm{PF}}$ of all $x=(v, \theta, p ,q)^\mathrm{T}$ satisfying the power flow equations in (\ref{pf_expanded}) is a smooth manifold since $\mathcal{M}_{\mathrm{PF}} = \mathrm{ker}\,F$ and $F$ is $C^2$ smooth with surjective derivative $DF_x$ at all $x \in \mathcal{M}_{\mathrm{PF}}$.
Mathematically, the AC-feasible power flow $x$ that we recover must lie in the power flow manifold $\mathcal{M}_{\mathrm{PF}}$.

In addition, $x$ must satisfy several security constraints. The security region $\mathcal{S}$ is represented as
\begin{equation}
\mathcal{S} = \{ x \in \mathbb{R}^{4n} \mid \underline{z} \le h(x) \le \overline{z} \}.
\label{feasible_set}
\end{equation}
Here, $\underline z,\overline z\in\mathbb R^m$ denote the componentwise lower and upper bounds on $h(x)$, respectively, and $m$ is the number of components of $h(x)$.
{Let $\mathcal N$ and $\mathcal G$ denote the sets of buses and generators, respectively. The set $\mathcal E$ contains one chosen orientation of each physical branch, and $\mathcal E^R:=\{(j,i)\mid(i,j)\in\mathcal E\}$ contains the reverse orientations.}
Let $h:\mathcal{M}_{\mathrm{PF}} \to \mathbb{R}^m$ be a smooth mapping that includes generator active and reactive powers, bus voltages, and branch flows. For branch $(i,j)$, let $s_{\ell,ij}^{2}(x):=p_{\ell,ij}^{2}(x)+q_{\ell,ij}^{2}(x)$ denote the squared apparent branch flow, where $p_{\ell,ij}$ and $q_{\ell,ij}$ are the active and reactive branch-flow components, respectively. The mapping is defined as
\begin{equation}
z = h(x) =
\bigl[s_{\ell,ij}(x),\, p_g(x),\, q_g(x),\, v(x)\bigr]^\mathrm{T}
\in \mathbb{R}^m.
\end{equation}
Specifically, these constraints are given by
\begin{subequations}
\begin{align}
0 \leq s_{\ell,ij} &\leq S_{\ell,ij}^{\text{max}},
&&\forall(i,j)\in\mathcal E\cup\mathcal E^R, \label{ineq4} \\
P^{\text{min}}_{g} \leq p_{g} &\leq P^{\text{max}}_{g},
&&\forall g\in\mathcal G, \label{ineq1} \\
Q^{\text{min}}_{g} \leq q_{g} &\leq Q^{\text{max}}_{g},
&&\forall g\in\mathcal G, \label{ineq2} \\
V^{\text{min}}_{i} \leq v_{i} &\leq V^{\text{max}}_{i},
&&\forall i\in\mathcal N. \label{ineq3}
\end{align}
\end{subequations}
For the single-period case, the security region $\mathcal S$ is defined by the static operating limits in \eqref{ineq4}-\eqref{ineq3}. For the multi-period case, this region is extended to a multi-period security region $\mathcal S_T$, which imposes \eqref{ineq4}-\eqref{ineq3} at each time period and additionally includes generator ramping limits between consecutive periods:
\begin{equation}
-R_g^{\text{down}}
\le
p_{g,t}-p_{g,t-1}
\le
R_g^{\text{up}},
\quad
\label{ineq_ramp}
\end{equation}
Here $R_g^{\text{up}}$ and $R_g^{\text{down}}$ denote the upward and downward ramping limits of generator $g$, respectively.

Moreover, the recovery process must be computationally efficient and robust for large-scale systems. 
In this paper, secure AC operating points are recovered from given DC solutions. 
Accordingly, the recovered generator active power outputs are expected to remain as close as possible to the original DC schedules, so as to preserve the planning-consistent dispatch with only minimal adjustments. 
Therefore, our recovery is primarily security-oriented rather than pursuing the cost-optimal solution.

\subsection{Framework}
The key idea of the proposed framework is to decompose the problematic task of directly obtaining secure AC operating points into two coordinated recovery stages: ``DC solutions $\Rightarrow$ AC-feasible operating points $\Rightarrow$ secure AC operating points''. Instead of solving a single large-scale nonconvex problem that simultaneously enforces the AC power flow equations and security constraints, the proposed framework first restores AC feasibility and then enforces operational security. By serializing these two recovery objectives, the framework significantly simplifies the recovery process and improves both convergence behavior and computational efficiency, particularly for large-scale operational simulations. The overall procedure is summarized as follows.

In stage I, DC solutions are recovered to AC-feasible operating points that satisfy the power flow equations but may contain potential security violations. The boundary conditions for power flow calculations are first supplemented with the AFR model proposed in this paper, and then Newton-Raphson power flow calculations are performed.

In stage II, the AC-feasible operating points with security violations are recovered to secure AC operating points that satisfy both the power flow equations and the security constraints. First, the security constraints are checked. Second, the SRR model is applied to these violating AC-feasible operating points. By adjusting the active and reactive power outputs of generators, secure AC operating points are achieved through iterative recovery.

\section{AC-Feasibility Recovery Model and Its Linearization} \label{section3}
In this section, the AFR model is proposed as an optimization problem that supplements DC solutions with reactive power and voltage information. The voltage and reactive power output limits serve as the fundamental constraints. Moreover, computational efficiency is improved through linearization techniques.
\subsection{AC-Feasibility Recovery Model}
After solving the DCED model, the active generation schedule is fixed, whereas the generator reactive power outputs $q_g$ and bus voltage magnitudes $v_i$ are not determined by the DCED solution. Since $q_g$ and $v_i$ are coupled through the AC power flow equations and need to satisfy the generator reactive power and bus voltage limits, they cannot be recovered independently. The AFR model is therefore formulated as a constrained optimization problem to jointly determine these missing AC-side quantities without re-optimizing the active generation schedule. Accordingly, AFR is positioned as AC-feasibility recovery under a fixed DC dispatch.

The objective is to minimize the active branch power flow difference between the AC and DC models:
\begin{equation}
\min {\rm{ }}\sum\limits_{(i,j) \in {\cal E}} {\left| {p_{\ell,ij} - p_{\ell,ji} - 2p_{\ell,ij}^{{\text{dc}}}} \right|}. 
\end{equation}
Here, $p_{\ell,ij}^{\mathrm{dc}}$ denotes the active power flow from bus $i$ to bus $j$ on branch $(i,j)$ in the given DCED solution. By introducing epigraph variables $z_{ij}$, the absolute-value objective can be equivalently reformulated as a linear objective with linear constraints:
\begin{equation}
\min \sum\limits_{(i,j) \in {\cal E}} {z_{ij}}, \label{obj2}
\end{equation}
subject to
\begin{subequations} \label{auxiliary}
\begin{align}
z_{ij} &\geq {p_{\ell,ij} - p_{\ell,ji} - 2p_{\ell,ij}^{{\text{dc}}}}, \label{auxiliary1}\\
z_{ij} &\geq - ({p_{\ell,ij} - p_{\ell,ji} - 2p_{\ell,ij}^{{\text{dc}}}}). \label{auxiliary2}
\end{align}
\end{subequations}
The constraints imposed on the AFR model are presented below.

The active and reactive branch power-flow equations are given by
\begin{subequations}
\begin{align}
p_{\ell,ij} &= {g_{ij}}(v_{i}^2 - v_{i}v_{j}\cos {\theta _{ij}}) - {b_{ij}}v_{i}v_{j}\sin {\theta_{ij}}, \label{cons1} \\
q_{\ell,ij} &= -{b_{ij}}(v_{i}^2 - v_{i}v_{j}\cos {\theta _{ij}}) - {g_{ij}}v_{i}v_{j}\sin {\theta_{ij}}. \label{cons1q}
\end{align}
\end{subequations}
The nodal reactive power balancing equations are given by
\begin{align}
 \sum\limits_{g \in {{\cal G}_i}} q_{g} - q_i^d=-\sum\limits_{j \in \cal N} {{B_{ij}}v_{i}}v_{j}\cos {\theta _{ij}} \notag \\ 
 + \sum\limits_{j \in \cal N} {{G_{ij}}v_{i}} v_{j}\sin {\theta _{ij}}, \label{cons2}
\end{align}
where ${\cal G}_i$ represents the set of generators that connect to bus $i$, and $q_i^d$ denotes the reactive load at bus $i$.

In the AFR model, the apparent power branch flow limits represented by \eqref{ineq4} are approximated by separate active- and reactive-flow bounds to keep the recovery problem tractable:
\begin{subequations}\label{afr_box}
\begin{align}
{-P_{\ell,ij}^{\text{max}}} \leq p_{\ell,ij} \leq P_{\ell,ij}^{\text{max}}, \label{afr_box_p}\\
{-Q_{\ell,ij}^{\text{max}}} \leq q_{\ell,ij} \leq Q_{\ell,ij}^{\text{max}}. \label{afr_box_q}
\end{align}
\end{subequations}
{Here, $P_{\ell,ij}^{\max}=Q_{\ell,ij}^{\max}=S_{\ell,ij}^{\max}$.} These two sets of bounds form {an outer} approximation of the circular apparent power security region. {Although this outer approximation may lead to potential apparent power violations, these violations will be properly addressed in the subsequent SRR stage. The final operating point is verified to satisfy the apparent power constraint.}

With the reactive power outputs $q_{g}$ of the generator and the voltage magnitudes $v_{i}$ of the bus as decision variables,  models \eqref{ineq1}-\eqref{ineq3} and \eqref{obj2}-\eqref{afr_box} form a quadratic constrained programming (QCP) problem. After solving this QCP problem, the recovered voltage magnitudes and reactive power outputs are used as boundary conditions for a subsequent Newton-Raphson power flow calculation to derive the final operating point that satisfies AC power flow equations.

\subsection{Linearization of the AFR Model}
Solving  models \eqref{ineq1}-\eqref{ineq3} and \eqref{obj2}-\eqref{afr_box} is time-consuming and impractical, especially as the system scale increases. To address these challenges, this section first approximates the nonlinear voltage product terms $v_iv_j$ using a linear approximation, and then constructs the linearized AFR model.

We first introduce a linear approximation of $v_i v_j$. 
Following the observation that voltage magnitudes at connected buses are typically close to each other~\cite{narimani2018improving,coffrin2014linear,li2020fast}, $v_i-v_j$ is small across branch $(i,j)$. For this local approximation, we introduce the auxiliary scalars $x=v_i^2$ and $y=v_j^2$. Since $x-y=v_i^2-v_j^2=(v_i-v_j)(v_i+v_j)$, $x-y$ is also small under normal operating conditions. Applying the Taylor expansion, we have 
\begin{equation}
v_i v_j
=
\frac{v_i^2+v_j^2}{2}
+
O\left((v_i-v_j)^2\right) \approx \frac{v_i^2+v_j^2}{2}. \label{vivj2}
\end{equation}

On the basis of (\ref{vivj2}), we rewrite constraints (\ref{cons1}), \eqref{cons1q}, and (\ref{cons2}) of the AFR model.
From (\ref{cons1}), we can derive:
\begin{equation}
 p_{\ell,ij} - p_{\ell,ji} = {g_{ij}}(v_{i}^2 - v_{j}^2) - 2{b_{ij}}v_{i}v_{j}\sin {\theta_{ij}}.
\end{equation}
Thus, by utilizing (\ref{vivj2}), the linearized branch power-flow constraints are given by:
\begin{equation}
 p_{\ell,ij} - p_{\ell,ji} = {g_{ij}}(v_{i}^2 - v_{j}^2) - {b_{ij}}(v_{i}^2 + v_{j}^2)\sin {\theta _{ij}},\label{cons3}
\end{equation}
and
\begin{align}
q_{\ell,ij} = -b_{ij}v_i^2 +\frac{1}{2}(v_i^2+v_j^2) (b_{ij}\cos\theta_{ij}-g_{ij}\sin\theta_{ij}). \label{cons3q}
\end{align}
Moreover, the linearized nodal reactive power balancing equations are obtained from (\ref{cons2}) as follows:
\begin{align}
 \sum\limits_{g \in {{\cal G}_i}} q_{g} - q_i^d=-\frac{1}{2}\sum\limits_{j \in \cal N} {B_{ij}}({v_{i}^2 + v_{j}^2})\cos {\theta _{ij}} \notag \\ 
 + \frac{1}{2}\sum\limits_{j \in \cal N} {G_{ij}}({v_{i}^2 + v_{j}^2})\sin {\theta _{ij}}. \label{cons4}
\end{align}
The voltage-magnitude bounds are rewritten as follows:
\begin{equation} 
(V^{\text{min}}_{i})^2 \leq v_{i}^2 \leq (V^{\text{max}}_{i})^2, \label{new_ineq2}
\end{equation}

Taking $v_{i}^2$ as the decision variables, models~\eqref{ineq1}-\eqref{ineq2}, \eqref{obj2}-\eqref{auxiliary}, \eqref{afr_box}, \eqref{cons3}-\eqref{cons3q}, and \eqref{cons4}-\eqref{new_ineq2} constitute a linear programming problem.

The linearized AFR model only supplements the missing AC boundary conditions. Power flow calculation is then performed, and its solution is used as the Stage-I AC-feasible operating point. This operating point satisfies the nonlinear AC power-flow equations but may still exhibit security violations, which are handled by the SRR model in Section~IV.

\section{Secure-Region Recovery Model}

This section introduces the SRR model. The goal of this section is to recover the AC-feasible operating point that may still violate security limits, i.e. $x \in \mathcal{M}_{\mathrm{PF}}\setminus \mathcal{S}$, to a nearby secure AC operating point, i.e. $x \in\mathcal{M}_{\mathrm{PF}}\cap\mathcal{S}$. We begin by presenting the necessary preliminaries, including the tangent space of the power flow manifold, the Riemannian descent direction, and the retraction operation, which together establish the method's geometric and analytical foundations. The second subsection outlines the overall procedure of the SRR model and explains how security recovery is performed on the manifold \cite{11173941}. Finally, we prove that under the SRR iteration scheme, each update produces an operating point that is closer to the security region than the previous one.
\subsection{Projected Newton Retraction Algorithm}
We first define the tangent space at a point $x$ on the manifold. Geometrically, the tangent space $\mathrm{T}_x \mathcal{M}_{\mathrm{PF}}$ represents the first-order (linear) approximation of the manifold $\mathcal{M}_{\mathrm{PF}}$ in a neighborhood of $x$. There is a structured formula for calculating $D\Phi_x$ at $(v,\theta)$ in \cite{7447032}, based on which we can define the tangent space as follows.
\begin{definition}[Tangent Space]
For each $x=(v, \theta, p ,q)^\mathrm{T} \in \mathcal{M}_{\mathrm{PF}}$, the tangent space $\mathrm{T}_x \mathcal{M}_{\mathrm{PF}}$ at $x$ is defined as the kernel of the Jacobian matrix $DF_x$, which is given by
\begin{equation} 
\mathrm{T}_x \mathcal{M}_{\mathrm{PF}} := \ker DF_x,\quad \quad DF_x = \begin{bmatrix} -D\Phi_x & I_{2n} \end{bmatrix}.
\end{equation}
\end{definition}

In classical Euclidean optimization, an iterative method generates
\(
x_k + \alpha_k d_k
\)
by first choosing a descent direction $d_k \in \mathbb{R}^{4n}$ such that $\langle \nabla f(x_k), d_k \rangle < 0$, and then taking a step $\alpha_k>0$ along this direction. If we apply this idea directly to the power flow manifold $\mathcal{M}_{\mathrm{PF}}\subset \mathbb{R}^{4n}$, the Euclidean direction $d_k$ will point outside the manifold, so the next iterate $x_{k+1}$ no longer satisfies the power flow equations.

To keep the iterates on $\mathcal{M}_{\mathrm{PF}}$, we restrict the search direction in the tangent space $\mathrm{T}_x \mathcal{M}_{\mathrm{PF}}$ and work with \emph{Riemannian descent
directions}. 
\begin{definition}[Riemannian descent direction]\label{def:riem_descent}
  Let $f:\mathcal{M}_{\mathrm{PF}}\to\mathbb{R}$ be a smooth function and $x\in\mathcal{M}_{\mathrm{PF}}$.  
  A vector $\xi$ is called a
  \emph{Riemannian descent direction} of $f$ at $x$ if $\xi \in \mathrm{T}_x \mathcal{M}_{\mathrm{PF}}$ and $\langle \mathrm{grad}_x f,\ \xi \rangle < 0$, where $\mathrm{grad}_x f= \mathrm{proj}_{\mathrm{T}_x \mathcal{M}_{\mathrm{PF}}} \nabla_x f$ denotes the Riemannian gradient, i.e., the orthogonal projection of the Euclidean gradient $\nabla_x f$ onto $\mathrm{T}_x\mathcal{M}_{\mathrm{PF}}$.
  \end{definition}
 This guarantees that the first-order change of $f$ along $\xi$ is negative while the motion remains tangent to the power flow manifold. A \emph{retraction} allows one to move a step $\alpha$ along the Riemannian descent direction $\xi$ within $\mathrm{T}_x \mathcal{M}_{\mathrm{PF}}$, and then project the resulting point back onto the manifold. We define the retraction as follows.

\begin{definition}[Retraction]\label{def:retraction}
Suppose $U \subseteq \mathrm{T}_x \mathcal{M}_{\mathrm{PF}}$ is a neighborhood of $0$. A retraction at $x \in \mathcal{M}_{\mathrm{PF}}$ is a smooth map $R_x: U \to \mathcal{M}_{\mathrm{PF}}$ satisfying $R_x(0) = x$ and $DR_x(0) = \mathrm{id}_{\mathrm{T}_x \mathcal{M}_{\mathrm{PF}}}$. Here $\mathrm{id}_{\mathrm{T}_x \mathcal{M}_{\mathrm{PF}}}$ denotes the identity map on the tangent space $\mathrm{T}_x \mathcal{M}_{\mathrm{PF}}$.
\end{definition}

{In practical Newton-Raphson power flow calculation, the prescribed components of $x=(v,\theta,p,q)\in\mathbb{R}^{4n}$ are held fixed, while the complementary components are updated. For example, at a $PV$ bus, $p$ and $v$ are fixed, while $q$ and $\theta$ are updated. This is modeled by a diagonal orthogonal projector $P\in\mathbb{R}^{4n\times 4n}$ onto the updatable variables. For each bus, the diagonal entries corresponding to variables fixed by its $PQ$, $PV$, or $V\theta$ specification are zero, and those corresponding to the remaining variables are one.} The process of Newton-Raphson power flow calculation can be formulated as a projected Newton retraction. This construction follows the general retraction framework in Riemannian optimization~\cite{absil2008optimization} and is related to prior studies on Newton retractions on manifolds~\cite{absil2012projection,zhang2020newton}.

\begingroup
\begin{algorithm}[!htbp]
\caption{Projected Newton Retraction}
\label{alg:newton_retraction}
\begin{algorithmic}[1]
\REQUIRE $x \in \mathcal{M}_{\mathrm{PF}}$, $\xi \in \mathrm{T}_x \mathcal{M}_{\mathrm{PF}}$, tolerance $\epsilon > 0$
\STATE $x_0 \leftarrow x + \xi$
\FOR{${\mu} = 0, 1, 2, \ldots$}
\STATE $x_{{\mu}+1} \leftarrow x_{{\mu}} \;-\; P\,DF_{x_{{\mu}}}^\mathrm{T}\,
        \bigl(DF_{x_{{\mu}}}\,P\,DF_{x_{{\mu}}}^\mathrm{T}\bigr)^{-1}\,F(x_{{\mu}})$
\IF{$\|F(x_{{\mu}+1})\|_2 < \epsilon$}
\STATE \textbf{break}
\ENDIF
\ENDFOR
\RETURN $x_{{\mu}+1}$
\end{algorithmic}
\end{algorithm}
\endgroup

\begin{theorem}\label{prop:newton_retraction}
 Alg. \ref{alg:newton_retraction} is indeed a retraction mathematically. 
\end{theorem}

\begin{proof}
Fix $x\in\mathcal{M}_{\mathrm{PF}}$. Since $F$ is $C^3$ and $DF_x$ is surjective, $DF_y$ has full row rank in a sufficiently small neighborhood of $x$~\cite{11173941}; see also~\cite[Lemma 1]{7447032}. For the bus-type-dependent projector $P$, the nonsingularity of the corresponding Newton-Raphson power flow Jacobian at $x$ ensures that $DF_yP$ has full row rank in a sufficiently small neighborhood of $x$. Hence, $DF_yP\,DF_y^{\mathrm T}$ is nonsingular in this neighborhood. Consider the projected Newton map
\begin{equation}\label{eq:NewtonMapP}
  \Psi(y) := y - P\,DF_y^\mathrm{T} \bigl(DF_y P DF_y^\mathrm{T}\bigr)^{-1} F(y).
\end{equation}
Since $F$ is $C^3$, the local Newton limit map
\begin{equation}
  N^\infty(y):=\lim_{{\mu}\to\infty}\Psi^{{\mu}}(y)
\end{equation}
is $C^2$ in a neighborhood $V$ of $x$ and maps $V$ into $\mathcal{M}_{\mathrm{PF}}$~\cite[Theorems~2.1 and~2.2]{Beyn1993}; see also~\cite[Proposition~4]{Adler2002}.
{Here, $\Psi^\mu$ denotes the $\mu$-fold composition of the projected Newton map $\Psi$, where $\mu=0,1,2,\ldots$, $\Psi^0(y)=y$, and $\Psi^{\mu+1}(y)=\Psi(\Psi^\mu(y))$.}
For $\xi$ in a sufficiently small neighborhood $U_x\subseteq \mathrm{T}_x\mathcal{M}_{\mathrm{PF}}$ of $0$, define
\begin{equation}
  R_x(\xi):=N^\infty(x+\xi).
\end{equation}
Then $R_x$ is $C^2$ and $R_x(\xi)\in\mathcal{M}_{\mathrm{PF}}$. Moreover, since $x\in\mathcal{M}_{\mathrm{PF}}$ implies $F(x)=0$, the projected Newton map leaves $x$ fixed, i.e., $\Psi(x)=x$. Hence $N^\infty(x)=x$, and therefore $R_x(0)=x$.

It remains to verify the first-order retraction property without differentiating the pointwise limit of Newton iterates. Every point $y\in\mathcal{M}_{\mathrm{PF}}\cap V$ is a fixed point of $\Psi$, so $N^\infty(y)=y, \forall y \in \mathcal{M}_{\mathrm{PF}}\cap V$. Thus
\begin{equation}\label{eq:DGxP}
  N^\infty=\mathrm{id}_{\mathcal{M}_{\mathrm{PF}}\cap V}\quad\text{on}\,{\mathcal{M}_{\mathrm{PF}}\cap V}.
\end{equation}
For any $\eta\in \mathrm{T}_x\mathcal{M}_{\mathrm{PF}}$, the regularity of $\mathcal{M}_{\mathrm{PF}}$ implies that there exists a $C^1$ curve $\gamma:(-\epsilon,\epsilon)\to\mathcal{M}_{\mathrm{PF}}\cap V$ with $\gamma(0)=x$ and $\gamma'(0)=\eta$. From \eqref{eq:DGxP}, $N^\infty(\gamma(t))=\gamma(t)$. Differentiating at $t=0$ by the standard chain rule gives
\begin{equation}
  DN^\infty(\gamma(0))[\gamma'(0)]=\gamma'(0),
\end{equation}
thus 
\begin{equation}
  DN^\infty(x)[\eta]=\eta.
\end{equation}
Finally, because $R_x(\xi)=N^\infty(x+\xi)$, for any $\eta\in \mathrm{T}_x\mathcal{M}_{\mathrm{PF}}$ we obtain
\begin{equation}
  DR_x(0)[\eta]=DN^\infty(x)[\eta]=\eta.
\end{equation}
Since $\eta$ was arbitrary, $DR_x(0)=\mathrm{id}_{\mathrm{T}_x\mathcal{M}_{\mathrm{PF}}}$. Therefore, $R_x$ satisfies the defining properties of a local projected Newton retraction.
\end{proof}

\subsection{Secure-Region Recovery Model}\label{subsec:ACSR}

To recover an AC-feasible operating point $x\in\mathcal{M}_{\mathrm{PF}}\setminus\mathcal{S}$ with security violations into the security region $\mathcal{S}=\{x:\ \underline z\le h(x)\le \overline z\}$, we minimize on the manifold a computable surrogate of the distance to $\mathcal{S}$. Specifically, we adopt the weighted violation metric
\begin{equation}\label{eq:phi_single_def1}
  \phi(x)=\langle w^+,(h(x)-\overline z)_+\rangle+\langle w^-,(\underline z-h(x))_+\rangle.
  \end{equation}
Here $w^+,\ w^-\in\mathbb{R}^m$ are positive weights. This metric serves as the target for decrease along $\mathcal{M}_{\mathrm{PF}}$.  $\phi$ is locally Lipschitz and Clarke regular, since it is a positive weighted sum of hinge-type terms $(h_i(x)-\bar{z}_i)_+$ and $(\underline{z}_i-h_i(x))_+$ with smooth $h_i$~\cite{Clarke1990}. Clarke regularity guarantees that the one-sided directional derivative of $\phi$ exists at every point and in every direction.

Given $x\in\mathcal{M}_{\mathrm{PF}}$, we compute a Riemannian descent direction $\xi$ by solving
\begin{subequations}\label{eq:FCR_DS_single}
\begin{align}
\min_{\xi,\ \delta^+,\ \delta^-}\quad
& \ \ \langle w^+,\delta^+\rangle + \langle w^-,\delta^-\rangle
   + \lambda\,\|\xi\|_{1} \label{eq:FCR_DS_obj}\\
\text{s.t.}\quad
& \ DF_{x}\,\xi = 0, \label{eq:FCR_DS_tangent}\\
& \ {h(x)+Dh_x\xi} - \overline z \ \le\ \delta^+, \label{eq:FCR_DS_up}\\
& \ \underline z - {\bigl(h(x)+Dh_x\xi\bigr)} \ \le\ \delta^-, \label{eq:FCR_DS_low}\\
& \ \delta^+,\ \delta^-\ge 0. \label{eq:FCR_DS_proj}
\end{align}
\end{subequations}
Here $\delta^\pm\in\mathbb{R}^m$ are soft slacks; $\lambda>0$ is an $\ell_1$ regularization weight introduced to minimize the total adjustment as much as possible and thereby promote sparse recovery directions. Constraint \eqref{eq:FCR_DS_tangent} enforces $\xi\in T_x\mathcal{M}_{\mathrm{PF}}=\ker DF_x$; \eqref{eq:FCR_DS_up}-\eqref{eq:FCR_DS_low} use the first-order linearization $h(x+\xi)\approx h(x)+Dh_x\xi$ to encode feasibility with slacks; and \eqref{eq:FCR_DS_proj} imposes nonnegativity of the slack variables. By applying absolute value linearization, problem~\eqref{eq:FCR_DS_single} can be reformulated as a linear programming problem.

To map a tangent step back to the manifold, we use the projected Newton map
\begin{equation}\label{eq:proj_newton_map_single}
  \Psi(x)\;=\;x\;-\;P\,DF_x^{\mathrm{T}}\bigl(DF_x\,P\,DF_x^{\mathrm{T}}\bigr)^{-1}F(x),
\end{equation}
which yields the retraction $R_{x}(\eta)$ by iterating \eqref{eq:proj_newton_map_single} from $y_0=x+\eta$ to convergence.

\begin{figure}[t]
\centering
\includegraphics[width=0.4\textwidth]{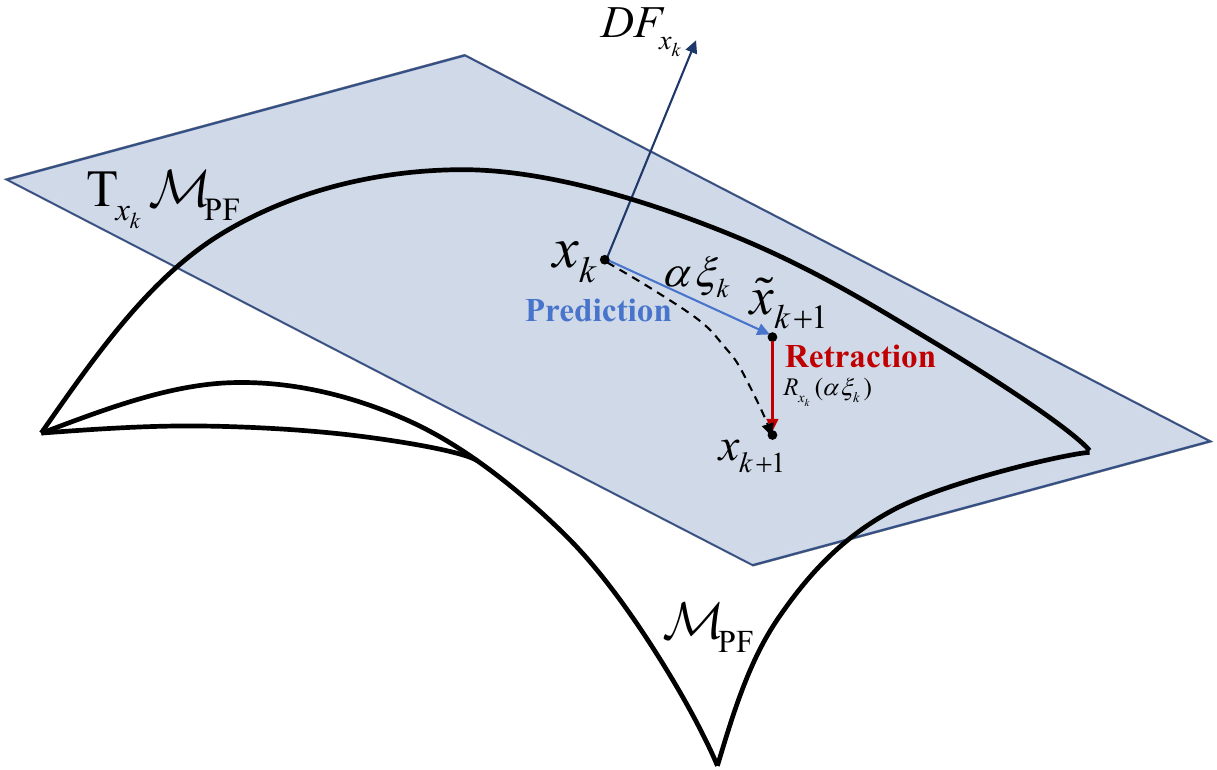}
\caption{Geometric illustration of the $k$-th SRR iteration. The curved surface represents the power flow manifold $\mathcal{M}_{\mathrm{PF}}$, and the semi-transparent blue plane is the tangent space $\mathrm{T}_{x_k} \mathcal{M}_{\mathrm{PF}}$. The blue solid arrow indicates the prediction step from $x_k$ to $\widetilde{x}_{k+1} = x_k + \alpha \xi_k$ on the tangent plane, the red solid arrow shows the retraction step mapping $\widetilde{x}_{k+1}$ back to $x_{k+1}$ on the manifold via $R_{x_k}(\alpha \xi_k)$, and the black dashed curve represents the equivalent single iteration path on the manifold from $x_k$ to $x_{k+1}$.}
\label{fig:ACSR_model}
\end{figure}

\begin{algorithm}[!ht]
\caption{SRR model}\label{alg:ACSR_single}
\begin{algorithmic}[1]
\REQUIRE Initial $x_0\in\mathcal{M}_{\mathrm{PF}}$; initial step size $\alpha_0$; tolerances $\varepsilon>0$; decrease search parameters $\beta\in(0,1)$.
\FOR{$k=0,1,2,\ldots$}
  \STATE Solve \eqref{eq:FCR_DS_single} at $x_k$ to obtain $\xi_k$.
  \STATE \textbf{Backtracking line search:} set $\alpha\leftarrow \alpha_0$.
  \REPEAT
  \STATE Predict $\widetilde{x}_{k+1}\leftarrow x_k+\alpha\,\xi_k$; 
  \STATE Retract $x^{\mathrm{trial}}\leftarrow R_{x_k}(\alpha\,\xi_k)$ via Algorithm \ref{alg:newton_retraction}.
  \STATE \textbf{if} $\phi(x^{\mathrm{trial}})\ \le\ \phi(x_k)$ \textbf{then} accept; \textbf{else} $\alpha\leftarrow \beta\alpha$.
  \UNTIL{decrease is satisfied}
  \STATE \textbf{Accept:} $x_{k+1}\leftarrow x^{\mathrm{trial}}$.
  \IF{$\|x_{k+1}-x_k\|_2\le \varepsilon$ \textbf{or} $\phi(x_{k+1})=0$}
     \STATE \textbf{stop}
  \ENDIF
\ENDFOR
\end{algorithmic}
\end{algorithm}
The SRR model shown in Algorithm~\ref{alg:ACSR_single} keeps every update on the power flow manifold while monotonically reducing the violation metric \(\phi\), as illustrated geometrically in Fig.~\ref{fig:ACSR_model}. At iteration $k$, we first solve \eqref{eq:FCR_DS_single} at $x_k$ to obtain the projected tangent direction $\xi_k$. We then begin a backtracking line search by setting step size $\alpha\leftarrow\alpha_0$. For each trial $\alpha$, we form the predictor $\widetilde{x}_{k+1}=x_k+\alpha\,\xi_k$ and retract back to the manifold via the projected Newton retraction $x^{\mathrm{trial}}=R_{x_k}(\alpha\,\xi_k)$. We next evaluate the decrease condition $\phi(x^{\mathrm{trial}})\le\phi(x_k)$; if it fails, we shrink the step by setting $\alpha\leftarrow\beta\alpha$ and repeat the prediction and retraction with the same direction $\xi_k$, until the decrease condition is satisfied. Once it holds, we accept the update and set $x_{k+1}\leftarrow x^{\mathrm{trial}}$, and we terminate when $\|x_{k+1}-x_k\|_2\le\varepsilon$ or $\phi(x_{k+1})=0$.

In the remainder of this subsection, we provide a rigorous proof that the SRR iteration constitutes a descent method for the violation metric~$\phi$. For sufficiently small step sizes $\alpha>0$, the trial update produced by the algorithm satisfies the key monotonicity property
\begin{equation}
  \phi(x^{\mathrm{trial}})\;\le\;\phi(x_k),
\end{equation}
so that each accepted iteration does not increase the violation metric.

\begin{proposition}
\label{prop:second_order_retraction}
Let $R_x : \mathrm{T}_x \mathcal{M}_{\mathrm{PF}} \to \mathcal{M}_{\mathrm{PF}}$ denote the projected Newton retraction. Then, for every $x\in\mathcal{M}_{\mathrm{PF}}$ there exist a neighborhood $U_x\subseteq \mathrm{T}_x\mathcal{M}_{\mathrm{PF}}$ of $0$ and a constant $C_R(x)>0$ such that
\begin{equation}
  R_x(\xi)\;=\;x + \xi + r_x(\xi),
  \label{eq:ret_second_order_expansion}
\end{equation}
with a remainder term satisfying
\begin{equation}
  \|r_x(\xi)\|_2\;\le\;C_R(x)\,\|\xi\|_2^2,
  \qquad \forall\,\xi\in U_x.
  \label{eq:ret_error_norm}
\end{equation}
\end{proposition}

\begin{proof}
By Theorem~\ref{prop:newton_retraction}, for each $x\in\mathcal{M}_{\mathrm{PF}}$ the map
$R_x : \mathrm{T}_x\mathcal{M}_{\mathrm{PF}} \to \mathcal{M}_{\mathrm{PF}}$
is $C^2$ on a neighborhood $U_x$ of $0$ by the smoothness of the Newton limit map under the full-rank condition~\cite{Beyn1993}. It
satisfies
\begin{equation}
  R_x(0) = x, 
  \qquad 
  DR_x(0) = \mathrm{id}_{\mathrm{T}_x \mathcal{M}_{\mathrm{PF}}}.
  \label{eq:ret_properties}
\end{equation}
The second-order Taylor expansion of $R_x$ at $\xi=0$ takes the form
\begin{equation}
  R_x(\xi)
  =
  R_x(0) 
  + DR_x(0)[\xi]
  + \tfrac{1}{2}D^2R_x(\tilde\xi)[\xi,\xi],
  \label{eq:ret_taylor}
\end{equation}
for some $\tilde\xi$ on the line segment between $0$ and $\xi$. Substituting \eqref{eq:ret_properties} into \eqref{eq:ret_taylor} yields \eqref{eq:ret_second_order_expansion}, 
where $r_x(\xi) = \frac{1}{2}D^2R_x(\tilde\xi)[\xi,\xi]$.

By continuity of the second derivative $D^2R_x$, after shrinking $U_x$ if necessary, there exists a constant $M_x>0$ such that, for all $\xi\in U_x$,
\begin{equation}
  \|D^2R_x(\tilde\xi)[\xi,\xi]\|_2\le M_x\|\xi\|_2^2.
\end{equation}
Thus,
\begin{equation}
  \|r_x(\xi)\|_2
  \le \frac{M_x}{2}\|\xi\|_2^2.
\end{equation}
Setting $C_R(x):=M_x/2$ gives \eqref{eq:ret_error_norm} and completes the proof.
\end{proof}

\begin{theorem}
\label{prop:decrease_new}
Let $\xi_k\in\mathrm{T}_{x_k}\mathcal{M}_{\mathrm{PF}}$ be the search direction produced by the direction subproblem~\eqref{eq:FCR_DS_single}, and suppose that it satisfies the first-order nonascending condition
\begin{equation}
    \dot\phi_k\le0,
    \label{eq:descent_condition_new}
\end{equation}
where
\begin{equation}
    \dot\phi_k
    :=
    \phi'(x_k;\xi_k)
    =
    \lim_{t\to0^+}
    \frac{\phi(x_k+t\xi_k)-\phi(x_k)}{t}
\end{equation}
denotes the one-sided directional derivative of $\phi$ along $\xi_k$. Then the retracted update accepted by the SRR line search,
\begin{equation}
    {x_{k+1} := R_{x_k}(\alpha\,\xi_k)}
\end{equation}
{satisfies the descent inequality}
\begin{equation}
    {\phi(x_{k+1}) \;\le\; \phi(x_k).}
    \label{eq:strict_descent_new}
\end{equation}
{Thus, every accepted SRR step does not increase the violation metric.}
\end{theorem}

\begin{proof}
{Fix $x_k\in\mathcal{M}_{\mathrm{PF}}$ and a tangent direction $\xi_k\in\mathrm{T}_{x_k}\mathcal{M}_{\mathrm{PF}}$ satisfying \eqref{eq:descent_condition_new}. By Proposition~\ref{prop:second_order_retraction}, for $\alpha>0$ sufficiently small we have}
\begin{equation}
  x_{k+1}
  = R_{x_k}(\alpha\,\xi_k)
  = x_k + \alpha\,\xi_k + r_{x_k}(\alpha\,\xi_k),
  \label{eq:ret_expansion_iterate_smooth}
\end{equation}
with
\begin{equation}
  \big\|r_{x_k}(\alpha\,\xi_k)\big\|_2
  \;\le\;C_R(x_k)\,\alpha^2\,\|\xi_k\|_2^2,
  \label{eq:ret_error_iterate_smooth}
\end{equation}
for some constant $C_R(x_k)>0$. By the Clarke regularity of $\phi$, the one-sided first-order expansion along the fixed direction $\xi_k$ gives
\begin{equation}
  \phi(x_k+\alpha\,\xi_k)
  =
  \phi(x_k)
  +
  \alpha\,\dot\phi_k
  +
  o(\alpha),
  \label{eq:phi_tangent_expansion_grad}
\end{equation}
for sufficiently small $\alpha > 0$. If $\xi_k=0$, then $R_{x_k}(\alpha\xi_k)=R_{x_k}(0)=x_k$, so the desired descent inequality holds trivially. Henceforth, assume $\xi_k\ne0$. Define the normalized descent rate
\begin{equation}
  c_k 
  := -\frac{\dot\phi_k}{\|\xi_k\|_2^{2}}
  \;\ge\;0,
  \label{eq:ck_def}
\end{equation}
where the nonnegativity follows from \eqref{eq:descent_condition_new}. Then \eqref{eq:phi_tangent_expansion_grad} becomes
\begin{equation}
  \phi(x_k+\alpha\,\xi_k)
  =
  \phi(x_k)
  -
  c_k\,\alpha\,\|\xi_k\|_2^{2}
  +
  o(\alpha).
  \label{eq:tangent_descent_smooth}
\end{equation}

Since $\phi$ is locally Lipschitz, there exist a neighborhood $U_k$ of $x_k$ and a constant $L_\phi>0$ such that, for any $x_1,x_2\in U_k$,
\begin{equation}
  \left|\phi(x_1)-\phi(x_2)\right|\le L_\phi\|x_1-x_2\|_2.
  \label{eq:local_lipschitz_smooth}
\end{equation}
For sufficiently small $\alpha$, both $x_{k+1}=R_{x_k}(\alpha\,\xi_k)$ and $x_k+\alpha\,\xi_k$ belong to $U_k$. Taking \eqref{eq:ret_expansion_iterate_smooth}, \eqref{eq:ret_error_iterate_smooth} and \eqref{eq:local_lipschitz_smooth}, it follows that
\begin{equation}
  \left|\phi(x_{k+1}) - \phi(x_k+\alpha\,\xi_k)\right|
  \le L_\phi\,C_R(x_k)\,\alpha^2\,\|\xi_k\|_2^2.
\label{eq:phi_retraction_gap_smooth}
\end{equation}
Combining \eqref{eq:tangent_descent_smooth} and 
\eqref{eq:phi_retraction_gap_smooth}, we obtain
\begin{equation}
  \begin{aligned}
  \phi(x_{k+1})
  &\le \phi(x_k)
       - c_k\,\alpha\,\|\xi_k\|_2^2 \\
  &\quad + L_\phi\,C_R(x_k)\,\alpha^2\,\|\xi_k\|_2^2
       + o(\alpha).
  \end{aligned}
\label{eq:key_descent_ineq_smooth}
\end{equation}
When $c_k>0$, choose $\alpha_1>0$ such that $|o(\alpha)|\le (c_k/4)\alpha\|\xi_k\|_2^2$ for all $0<\alpha\le\alpha_1$. Then, for any
\begin{equation}
  0<\alpha\le
  \bar\alpha_k:=
  \min\left\{\alpha_1,\ \frac{c_k}{4L_\phi C_R(x_k)}\right\},
\end{equation}
the $o(\alpha)$ term and the second-order retraction error are dominated by the linear decrease term. Therefore,
\begin{equation}
  \phi(x_{k+1})
  \le
  \phi(x_k)
  -\frac{c_k}{2}\,\alpha\,\|\xi_k\|_2^2
  \le \phi(x_k).
\end{equation}
When $c_k=0$, the first-order model only indicates a nonincreasing tangent direction. In this case, the SRR line search accepts a trial point only after directly verifying $\phi(x^{\mathrm{trial}})\le\phi(x_k)$. Hence the accepted update still satisfies \eqref{eq:strict_descent_new}.
The above derivation completes the proof.
\end{proof}

In summary, the SRR iteration achieves descent in the violation metric $\phi$ by combining a first-order improvement along the power flow manifold with a retraction whose error is second order in the step size. Moving along the tangent direction $\xi_k$ produces a first-order reduction in $\phi$, while the deviation introduced by the projected Newton retraction is only $O(\alpha^2)$; hence, for sufficiently small $\alpha>0$, each accepted iteration does not increase $\phi$. The second-order retraction error is inherently linked to the curvature of the power flow manifold: in regions with small curvature, the retraction stays close to the tangent prediction, whereas in highly curved regions larger discrepancies can arise, necessitating smaller step sizes and more iterations. To balance robustness and efficiency, the SRR framework employs a backtracking line search that greedily enlarges the trial step while preserving monotone descent, thereby ensuring both reliable reduction of violations and rapid progress toward the secure AC operating region.

\section{Case Studies}
\subsection{Case Description}

In this section, we conduct numerical experiments on several IEEE, PEGASE, and Polish benchmark systems, whose sizes range from 24 to 3012 buses. All network data are taken from the MATPOWER 7.1 package~\cite{5491276}. 
In all case studies, constraint violations are quantified by the metric $\phi$ in~\eqref{eq:phi_single_def1}. The weight vectors $w^+$ and $w^-$ are design parameters that can be tuned to reflect the relative importance of different constraints and potentially asymmetric system tolerance to upper- and lower-bound violations. In principle, larger weights can be assigned to more critical limits. In this work, unless otherwise stated, we adopt a normalized choice in which each constraint component is scaled by its admissible range, namely
\begin{equation}
  w_j^+ = w_j^- := \bigl(\overline{z}_j - \underline{z}_j\bigr)^{-1}, \qquad j = 1,\dots,m.
\end{equation}
With this selection, $\phi$ provides a measure of the distance to the security box, so that violations across different types of variables are placed on a comparable scale. 

To assess the effectiveness of the proposed SRR method, we benchmark it against a direct nonlinear optimization approach that jointly enforces the AC power flow equations and operational constraints within a nonlinear program solved by IPOPT. The comparison evaluates three aspects: (i) feasibility robustness, i.e., whether a method can find a secure AC operating point for all tested scenarios; (ii) computational efficiency, measured by the total running time; and (iii) solution quality, reflected by the optimality gap and constraint satisfaction.

The rest of this section is organized as follows. Subsection~\ref{case0} presents the results of the two-step secure AC operating point recovery framework. Subsection~\ref{case1} presents the results of the proposed SRR model for recovering secure AC operating points. The code in this section is developed in MATLAB R2024b. Linear optimization problems are solved with Gurobi 12.0.0, and nonconvex problems are solved with IPOPT. The computations are performed on a workstation with an AMD 7950X 16-core processor and 128 GB of RAM.

\subsection{Operation Results with AC Security Recovery} \label{case0}

\begin{figure}[!t]
  \centering
  \includegraphics[width=0.9\columnwidth]{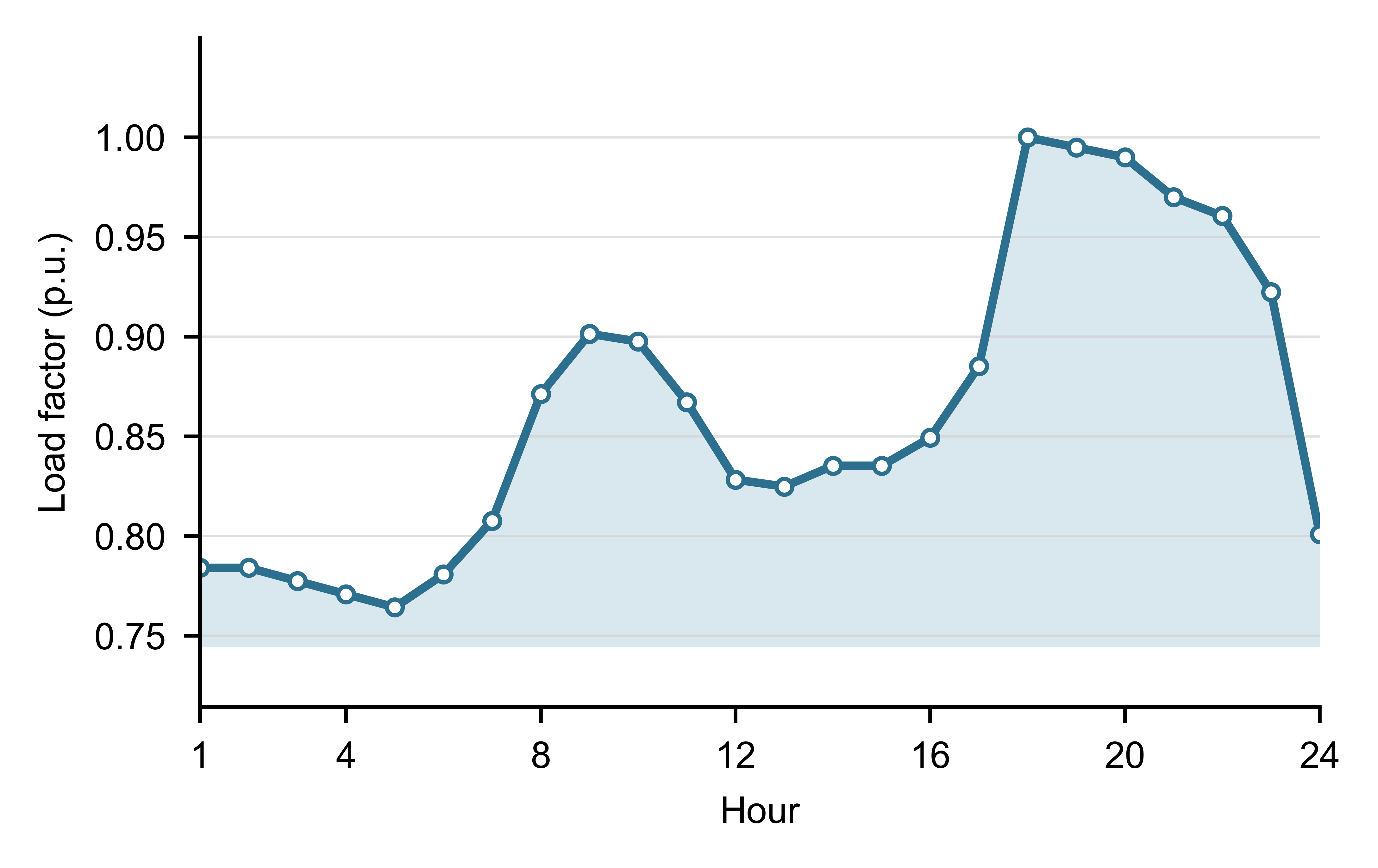}
  \caption{Normalized 24-hour load profile used in the daily operating simulations.}
  \label{fig:load_24h}
\end{figure}

In this subsection, we present the results of the two-step secure AC operating point recovery framework in the context of operational simulations. The boundary conditions are specified as follows. Generator parameters, network topology, and operational security constraints are taken directly from the corresponding benchmark systems. 
For single-period simulations, the load demand is taken directly from the system data. For multi-period simulations, we consider a 24-period daily horizon with a one-hour control interval. The active and reactive loads at each period are constructed by scaling the base-case bus loads using the normalized daily load factor shown in Fig.~\ref{fig:load_24h}. The load factor varies from approximately 0.76 to 1.00 p.u., representing a typical daily operating profile rather than an abnormal loading condition far from the nominal case.
Under these fixed boundary conditions, DC scheduling solutions are first generated.

For clarity, the IPOPT baseline solves the standard AC-OPF nonlinear program. Let $\cal T$ denote the set of time periods. The baseline model is written as
\begin{subequations}
\begin{align}
\min \quad
& \sum_{t\in\mathcal{T}}\sum_{g\in\mathcal{G}} c_g p_{g,t} \\
\text{s.t.}\quad
& \begin{aligned}
&\sum_{g\in\mathcal{G}_i} p_{g,t}-p_{i,t}^{d}
\\
&\quad = \sum_{j\in\mathcal{N}}v_{i,t}v_{j,t}
\left(G_{ij}\cos\theta_{ij,t}
+B_{ij}\sin\theta_{ij,t}\right),
\end{aligned} \\
& \begin{aligned}
&\sum_{g\in\mathcal{G}_i} q_{g,t}-q_{i,t}^{d}
\\
&\quad = \sum_{j\in\mathcal{N}}v_{i,t}v_{j,t}
\left(G_{ij}\sin\theta_{ij,t}
-B_{ij}\cos\theta_{ij,t}\right),
\end{aligned} \\
&P^{\text{min}}_{g} \leq p_{g} \leq P^{\text{max}}_{g}, \\
&Q^{\text{min}}_{g} \leq q_{g} \leq Q^{\text{max}}_{g}, \\
&V^{\text{min}}_{i} \leq v_{i} \leq V^{\text{max}}_{i}, \\
& {0} \leq s_{\ell,ij} \leq S_{\ell,ij}^{\text{max}}, \\
& -R_g^{\text{down}} \le p_{g,t}-p_{g,t-1} \le R_g^{\text{up}}.
\end{align}
\end{subequations}
Here, $p_{g,t}$ denotes the active power output of generator $g$ at period $t$, and $c_g$ is its linear generation-cost coefficient. The quantities $p_{i,t}^{d}$ and $q_{i,t}^{d}$ denote the active and reactive loads at bus $i$ and period $t$, respectively. The ramping limits hold for all $g\in\mathcal{G}$ and $t=2,\ldots,|\mathcal{T}|$. For the single-period comparison, the ramping constraint is removed.

The secure AC operating point recovery results for the daily operating simulations are summarized in Table~\ref{tab:daily_op}. For the small- and medium-scale systems (up to \texttt{case300}), both the proposed two-stage method and the IPOPT-based nonlinear AC simulation successfully return secure AC operating points, but the computational effort is markedly different: the proposed method completes the full DCED-AFR-SRR pipeline within $0.03$-$6.83$~s, whereas IPOPT requires $4.14$~s on \texttt{case30} and up to $1005.33$~s on \texttt{case300}. The recovered operating costs remain close to the IPOPT solutions, with signed cost gaps ranging from $-1.32\%$ to $1.21\%$ for all cases where IPOPT converges. For the large-scale systems (\texttt{case1354}-\texttt{case3012}), IPOPT fails to obtain a secure AC operating point under the same modeling and initialization settings. In contrast, the proposed method consistently converges to secure AC operating points with runtimes ranging from $67.18$~s on \texttt{case1354} to $519.50$~s on \texttt{case2869}. The DCED costs are reported lower as expected, which means that enforcing nonlinear AC feasibility and security may increase the operating cost relative to the DCED solution. Overall, these results demonstrate that the two-stage framework scales robustly to realistically sized transmission networks and can efficiently provide secure AC operating states for subsequent security and stability studies, even when a generic nonlinear solver struggles to converge.

\begin{table}[t]
  \centering
  \caption{Daily operational simulation with two-stage secure AC operating point recovery}
  \label{tab:daily_op}
  \begin{threeparttable}
  \begingroup
  \footnotesize
  \setlength{\tabcolsep}{4pt}
  \begin{tabular}{@{}lcccccc@{}}
    \toprule
    \midrule
    & \multicolumn{1}{c}{DCED} & \multicolumn{3}{c}{Our Method} & \multicolumn{2}{c}{IPOPT} \\
    \cmidrule(lr){2-2}\cmidrule(lr){3-5}\cmidrule(lr){6-7}
    Case   & {cost (\$)} & {time\tnote{1} (s)} & {cost (\$)} & {Gap\tnote{2} (\%)} & {time (s)} & {cost (\$)}     \\
    \midrule
    \texttt{case24}   & 9310 & 0.03 &   9355 & -1.32 & 37.85  &   9480 \\
    \texttt{case30}   & 61.49 & 0.05   &     67.67 & 1.21 &  4.14  &     66.86 \\
    \texttt{case39}   & 387.74 & 0.09   &    389.58 & 0.07 &  7.76  &    389.29 \\
    \texttt{case57}   & 5169 & 0.19   &   5254 & 0.65 &  6.75  &   5221 \\
    \texttt{case89}   & 1182 & 0.52   &   1207 & 0.57 & 29.41  &   1200 \\
    \texttt{case118}  & 17530 & 1.22   &  19300 & 0.68 & 97.71  &  19170 \\
    \texttt{case300}  & 97229 & 6.83   & 106410 & 0.72 & 1005.33& 105651 \\
    \texttt{case1354} & 15097 & 67.18  &  15375 & {--} & {--}\tnote{3} & {--} \\
    \texttt{case2383} & 331320 & 248.16& 348259 & {--} & {--}     & {--}      \\
    \texttt{case2736} & 201681 & 254.60 & 211567 & {--} & {--}     & {--}      \\
    \texttt{case2869} & 27366 & 519.50 &  27848 & {--} & {--}     & {--}      \\ 
    \texttt{case3012} & 350430 & 456.79 & 369281 & {--} & {--}     & {--}      \\
    \midrule
    \bottomrule
  \end{tabular}
  \endgroup
  \begin{tablenotes}
    \footnotesize
    \item[1] For the proposed method, the reported runtime includes the DCED phase, the AFR stage, and the SRR stage.
    \item[2] The cost gap is computed as $(c-c_{\text{IPOPT}})/c_{\text{IPOPT}}\times100\%$.
    \item[3] ``--'' indicates that IPOPT fails to obtain a secure AC operating point within the prescribed time limit. 
  \end{tablenotes}
  \end{threeparttable}
\end{table}

The single-period secure AC operating point recovery results are reported in Table~\ref{tab:single_op}. This experiment is motivated by the observation in the daily operating simulations that large-scale multi-period nonlinear AC models are often complex to solve directly; we therefore compare these methods on a single representative operating hour, with particular attention to the systems (\texttt{case1354}--\texttt{case3012}) where IPOPT previously failed in the multi-period setting. The proposed two-stage framework obtains secure AC operating points for all tested systems and is consistently faster than IPOPT, with runtimes ranging from less than $0.01$~s to $8.39$~s compared with $0.18$-$937.81$~s for IPOPT. MIPS is highly efficient for several single-snapshot AC-OPF cases and is faster on some large-scale systems, but it fails to return a secure AC operating point for \texttt{case3012}. In terms of cost, the proposed method remains close to the IPOPT baseline in most cases: the signed gap is below $3\%$ in eleven of the twelve systems, with the only larger deviation on \texttt{case2383}. This larger gap reflects the recovery-oriented objective of the proposed framework, which prioritizes obtaining secure AC operating points that preserve the given DC dispatch scenario. Overall, the single-period results confirm that the proposed method provides robust and computationally efficient secure AC operating point recovery, particularly for large systems where nonlinear AC-OPF solvers may become slow or fail to converge.

\begin{table}[t]
  \centering
  \caption{Single-period operational simulation with two-stage secure AC operating point recovery}
  \label{tab:single_op}
  \begin{threeparttable}
  \begingroup
  \scriptsize
  \setlength{\tabcolsep}{2pt}

  \begin{tabular}{@{}lccccccccc@{}}
    \toprule
    \midrule
    & \multicolumn{1}{c}{DCED} & \multicolumn{3}{c}{Our Method} & \multicolumn{2}{c}{IPOPT} & \multicolumn{3}{c}{MIPS\tnote{1}} \\
    \cmidrule(lr){2-2}\cmidrule(lr){3-5}\cmidrule(lr){6-7}\cmidrule(lr){8-10}
    Case   & {cost(\$)} & {time(s)} & {cost(\$)} & Gap(\%) & {time(s)} & {cost(\$)} & {time(s)} & {cost(\$)} & Gap(\%) \\
    \midrule
    \texttt{case24}   & 477.37 & $<$0.01 &   478.93 & -2.42 & 0.86   &   490.80 & 0.03 &   492.04 & 0.25 \\
    \texttt{case30}   & 3.10 & $<$0.01 &     3.20 & 0.95 & 0.24   &     3.17 & 0.03 &     3.17 & 0.00 \\
    \texttt{case39}   & 18.76 & $<$0.01 &    18.87 & 0.11 & 0.39   &    18.85 & 0.02 &    18.89 & 0.21 \\
    \texttt{case57}   & 250.16 & $<$0.01 &   254.62 & 0.49 & 0.18   &   253.38 & 0.02 &   307.60 & 21.40 \\
    \texttt{case89}   & 57.27 & 0.04 &    58.96 & 1.34 & 1.25   &    58.18 & 0.05 &    58.18 & 0.00 \\
    \texttt{case118}  & 848.40 & 0.02 &   869.37 & 0.74 & 1.99   &   863.00 & 0.05 &   863.00 & 0.00 \\
    \texttt{case300}  & 4705.1 & 0.24 &  4812.5 & 1.22 & 5.71   &  4754.3 & 0.09 &  4868.5 & 2.40 \\
    \texttt{case1354} & 735.96 & 1.33 &   746.06 & 0.72 & 23.26  &   740.69 & 1.19 &   740.72 & 0.00 \\
    \texttt{case2383} & 17994 & 4.48 & 19772 & 4.99 & 33.35  & 18832 & 1.63 & 18875 & 0.23 \\
    \texttt{case2736} & 9980.5 & 2.96 & 10361 & 1.26 & 45.21  & 10232 & 1.53 & 10236 & 0.04 \\
    \texttt{case2869} & 1324.3 & 8.39 &  1350 & 0.75 & 66.21  &  1340 & 3.93 &  1340 & 0.00 \\
    \texttt{case3012} & 20579 & 7.40 & 21215 & 2.59 & 937.81 & 20680 & {--}\tnote{2} & {--} & {--} \\
    \midrule
    \bottomrule
  \end{tabular}
  \begin{tablenotes}
  \footnotesize
  \item[1] MIPS denotes MATPOWER Interior Point Solver.
  \item[2] ``--'' indicates that MIPS fails to converge.

  \end{tablenotes}
  \endgroup
  \end{threeparttable}
\end{table}

\subsection{Performance of the SRR Model} \label{case1}
This subsection assesses the performance of the proposed SRR model through single-period secure-region recovery experiments. We evaluate its effectiveness by comparing the violation metric~$\phi$ and operating cost before and after recovery, and illustrate detailed recovery results for \texttt{case2869}, which exhibits the most significant initial violation.

Table~\ref{tab:recovery} summarizes the secure-region recovery results for 12 benchmark systems ranging from \texttt{case24} to \texttt{case3012}. Before recovery, the violation metric $\phi$ exhibits substantial variation: some systems are already secure (e.g., \texttt{case24} and \texttt{case39} with $\phi=0$), while large-scale systems show severe violations (e.g., \texttt{case1354} with $\phi=116.71$ and \texttt{case2869} with $\phi=242.62$). After SRR iterations, all systems achieve $\phi=0.00$, indicating successful recovery to secure AC operating points. The operating cost remains close to the pre-recovery value for most cases (e.g., \texttt{case118} increases from 869.07 to 869.37), with larger adjustments on some large-scale systems. All tested systems terminate within 0-13 iterations. Overall, SRR provides a robust, scalable recovery method that eliminates security violations while maintaining economic consistency.

\begin{table}[t]
  \centering
  \caption{Comparisons before and after SRR recovery}
  \label{tab:recovery}
  \begin{threeparttable}
  \begingroup
  \footnotesize 
  \setlength{\tabcolsep}{8pt}

  \begin{tabular}{@{}lrrrrr@{}}
    \toprule
    \midrule
    & \multicolumn{2}{c}{Before Recovery} & \multicolumn{2}{c}{After Recovery} \\
    \cmidrule(lr){2-3}\cmidrule(lr){4-5}
    Case   & {$\phi$} & {cost (\$)} & {$\phi$} & {cost (\$)} & Iterations \\
    \midrule
    \texttt{case24}   & 0.00\tnote{1} & 478.93 & -- & -- & -- \\
    \texttt{case30}   & 0.034 & 3.18 & 0.00 & 3.20 & 1 \\
    \texttt{case39}   & 0.00\tnote{1} & 18.87 & -- & -- & -- \\
    \texttt{case57}   & 2.47 & 254.59 & 0.00 & 254.62 & 1 \\
    \texttt{case89}   & 23.85 & 58.69 & 0.00 & 58.96 & 3 \\
    \texttt{case118}  & 1.83 & 869.07 & 0.00 & 869.37 & 1 \\
    \texttt{case300}  & 15.44 & 4801.6 & 0.00 & 4812.5 & 5 \\
    \texttt{case1354} & 116.71 & 745.95 & 0.00 & 746.06 & 8 \\
    \texttt{case2383} & 35.49 & 17994 & 0.00 & 19772 & 3 \\
    \texttt{case2736} & 20.60 & 10285 & 0.00 & 10361 & 13 \\
    \texttt{case2869} & 242.62 & 1349 & 0.00 & 1350 & 5 \\
    \texttt{case3012} & 33.43 & 20678 & 0.00 & 21215 & 5 \\
    \midrule
    \bottomrule
  \end{tabular}
  \endgroup
  \begin{tablenotes}
    \footnotesize
    \item[1] ``$\phi=0.00$'' indicates that the initial AC-feasible operating point already satisfies all security constraints, i.e., it is already a secure AC operating point.
  \end{tablenotes}
  \end{threeparttable}
\end{table}

\begin{figure}[!t]
  \centering
  \includegraphics[width=0.95\linewidth]{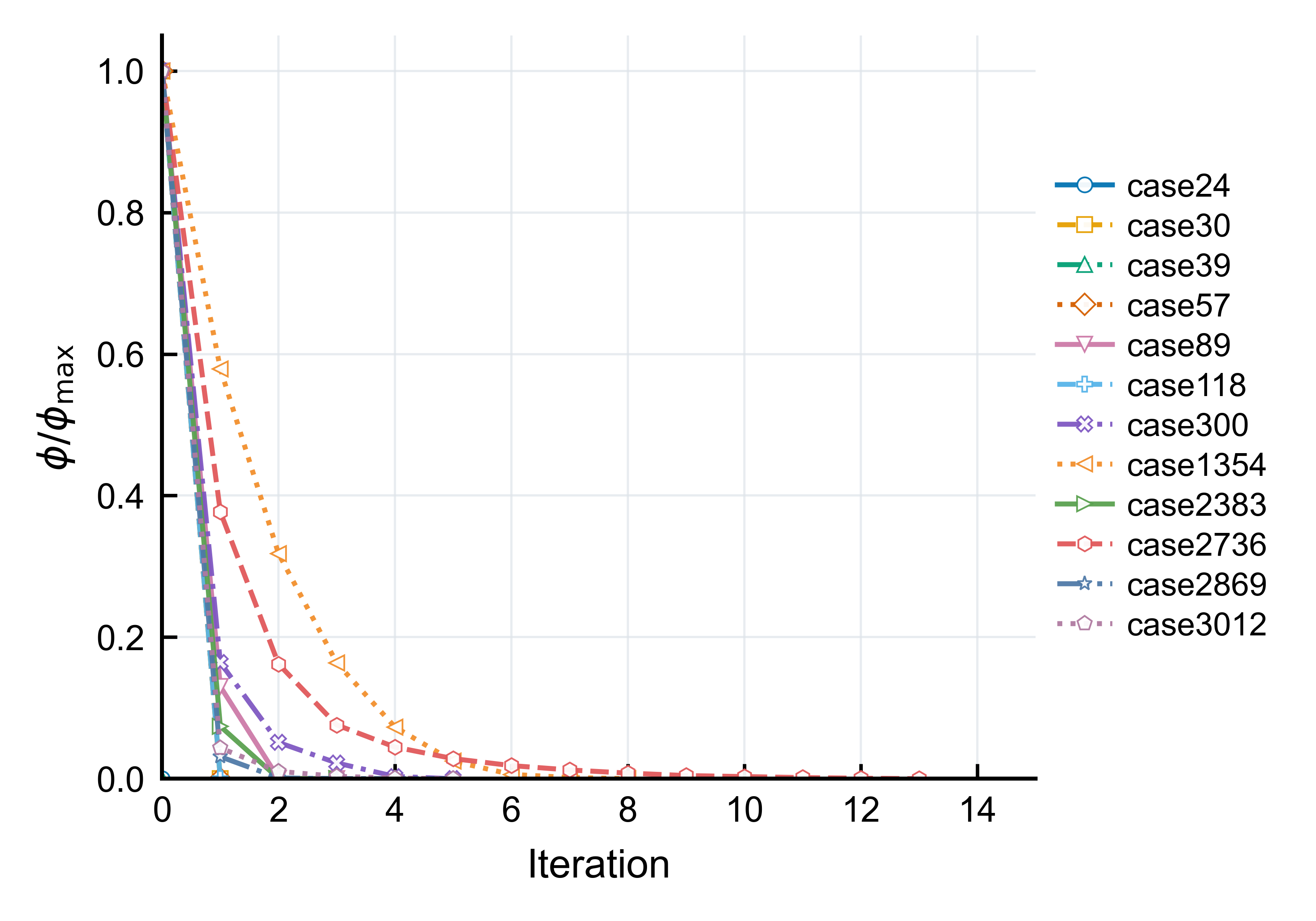}
  \caption{Normalized violation metric during secure-region recovery.}
  \label{decrease_fig}
\end{figure}

\begin{figure}[!t]
  \centering
  \subfloat[Recovery results obtained for $v_i$]{
      \label{fig_v}
      \includegraphics[width=0.95\linewidth]{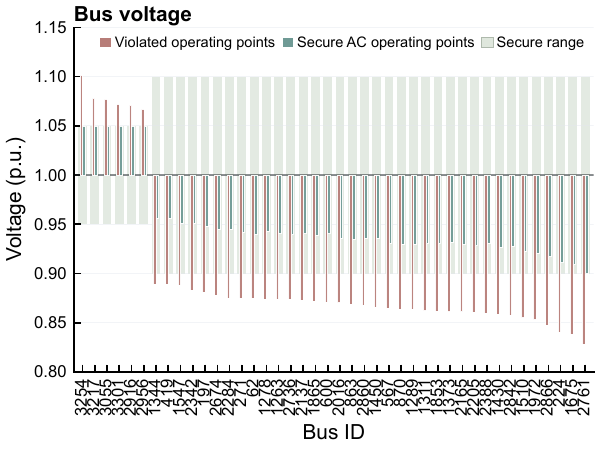}
      }
      \\
  \subfloat[Recovery results obtained for $q_g$]{
      \label{fig_q}
      \includegraphics[width=0.95\linewidth]{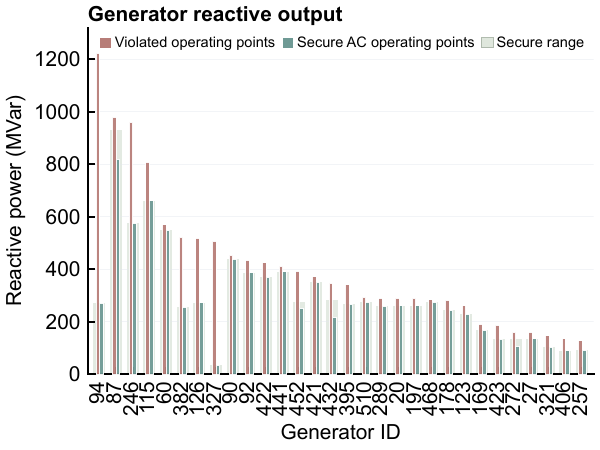}
      }
    \\
  \subfloat[Recovery results obtained for $s_{\ell,ij}$]{
      \label{fig_pl}                     
      \includegraphics[width=0.95\linewidth]{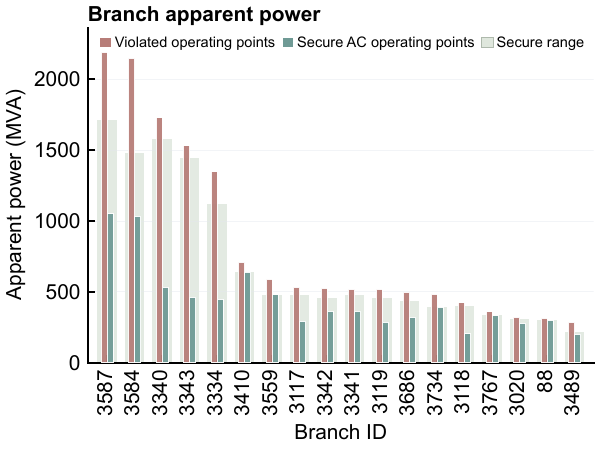}
      }
    \\
  \caption{Recovery results for selected violating variables in the \texttt{case2869} test system in single-period operation.}
  \label{ACSR_fig}
\end{figure}

Figure~\ref{decrease_fig} illustrates the normalized violation metric $\phi/\phi_{\max}$ over the SRR iterations for all test systems. Here, $\phi_{\max}$ denotes the maximum value of $\phi$ over the SRR iterates for each test system. For \texttt{case24} and \texttt{case39}, where $\phi_{\max}=0$, the normalized metric is set to zero. Across all cases, the curves exhibit a monotonic decrease, entirely consistent with the theoretical result in Theorem~\ref{prop:decrease_new}. For the small- and medium-scale IEEE systems (up to \texttt{case300}), secure AC operating points are typically achieved within 0-5 iterations, with several cases reaching $\phi=0$ in no more than one iteration. The PEGASE and Polish systems exhibit a similar convergence pattern but require more iterations in some cases. In particular, \texttt{case1354} converges within 8 iterations, while \texttt{case2736} requires 13 iterations to eliminate all violations. Notably, even the most severely violating system (\texttt{case2869}) exhibits a rapid decay of the normalized metric and attains a secure AC operating point within 5 iterations.
The variation in iteration counts across systems can be interpreted geometrically via the curvature of the power flow manifold. 
In regions with higher curvature, larger retraction errors force the line search to take smaller steps to preserve monotonic descent, leading to more iterations (as in \texttt{case2736}).

Figure~\ref{ACSR_fig} and Table~\ref{tab_final} provide a detailed view of the secure-region recovery for the most severely violating system, \texttt{case2869}. As shown in Fig.~\ref{fig_v}, the initial AC-feasible operating point contains both undervoltage and overvoltage violations. The most critical undervoltage occurs at Bus~\#2761, where the voltage is 0.83~p.u., i.e., 0.07~p.u. below its lower limit of 0.90~p.u. Other representative undervoltage violations appear at Bus~\#1675, Bus~\#224, Bus~\#2866, Bus~\#1972, Bus~\#1510, and Bus~\#2842, with initial voltages between 0.84 and 0.86~p.u. Bus~\#3254 exhibits an overvoltage violation, with 1.10~p.u. against the upper limit of 1.05~p.u. After SRR recovery, all listed voltages are restored to their admissible ranges. In particular, the two boundary cases are corrected to the corresponding limits: Bus~\#2761 is recovered to 0.90~p.u. and Bus~\#3254 is reduced to 1.05~p.u.
\begin{table}[!t]
  \centering
  \caption{Recovery results for selected violating variables in the \texttt{case2869} test system in single-period operation.}
  \label{tab_final}
  \setlength{\tabcolsep}{2pt}      
  \renewcommand{\arraystretch}{1.05}
  \footnotesize                    
  \resizebox{\columnwidth}{!}{
  \begin{threeparttable}
  \begin{tabular}{@{}lllrr@{}}
    \toprule
    \midrule
    Violation type & Location & Range & Violated sol. & \textbf{Final sol.} \\
    \midrule
    \multirow{8}{*}{$v$ (p.u.)}
      & Bus~\#2761 & [0.90, 1.10] & 0.83 & \textbf{0.90} \\
      & Bus~\#1675 & [0.90, 1.10] & 0.84 & \textbf{0.91} \\
      & Bus~\#224  & [0.90, 1.10] & 0.84 & \textbf{0.91} \\
      & Bus~\#2866 & [0.90, 1.10] & 0.85 & \textbf{0.92} \\
      & Bus~\#3254 & [0.95, 1.05] & 1.10 & \textbf{1.05} \\
      & Bus~\#1972 & [0.90, 1.10] & 0.85 & \textbf{0.92} \\
      & Bus~\#1510 & [0.90, 1.10] & 0.86 & \textbf{0.92} \\
      & Bus~\#2842 & [0.90, 1.10] & 0.86 & \textbf{0.93} \\
    \midrule
    \multirow{8}{*}{$q_g$ (MVar)}
      & Gen.~\#94  & [-94.9, 272.3]  & 1222.7 & \textbf{272.3}  \\
      & Gen.~\#327 & [-16.4, 35.7]   & 507.1 & \textbf{35.7} \\
      & Gen.~\#246 & [-158.2, 576.8] & 959.4 & \textbf{576.8} \\
      & Gen.~\#382 & [-112.3, 255.2] & 523.1 & \textbf{255.2} \\
      & Gen.~\#126 & [-94.1, 273.5]  & 518.3 & \textbf{273.5} \\
      & Gen.~\#115 & [-257.6, 661.9] & 807.7 & \textbf{661.9} \\
      & Gen.~\#452 & [-90.9, 276.8]  & 393.8 & \textbf{251.2} \\
      & Gen.~\#395 & [-100.9, 267.3] & 341.7 & \textbf{267.3} \\
    \midrule
    \multirow{8}{*}{$s_{\text{branch}}$ (MVA)\tnote{1}}
      & Branch~\#3584 & [0, 1481.0] & 2149.8 & \textbf{1035.9} \\
      & Branch~\#3587 & [0, 1711.0] & 2190.9 & \textbf{1052.0} \\
      & Branch~\#3334 & [0, 1119.0] & 1349.2 & \textbf{449.7} \\
      & Branch~\#3340 & [0, 1580.0] & 1729.3 & \textbf{534.5} \\
      & Branch~\#3559 & [0, 481.0] & 589.0 & \textbf{481.0} \\
      & Branch~\#3734 & [0, 390.0] & 485.7 & \textbf{390.0} \\
      & Branch~\#3343 & [0, 1448.0] & 1531.7 & \textbf{461.5} \\
      & Branch~\#3410 & [0, 637.0] & 707.7 & \textbf{637.0} \\
    \midrule
    \bottomrule
  \end{tabular}
  \begin{tablenotes}
    \footnotesize
    \item[1] $s_{\text{branch}}$ denotes the larger of the two terminal apparent-power magnitudes.
  \end{tablenotes}
  \end{threeparttable}
  }
\end{table}

A similar correction is observed for the generator reactive power outputs in Fig.~\ref{fig_q}. The initial AC-feasible operating point exhibits extensive upper-limit violations of $q_g$. The largest violation occurs at Gen.~\#94, whose reactive output reaches 1222.7~MVar, exceeding its upper limit of 272.3~MVar by about 950.4~MVar. Gen.~\#327 and Gen.~\#246 also show pronounced violations, with 507.1~MVar against a 35.7~MVar upper limit and 959.4~MVar against a 576.8~MVar upper limit, respectively. Additional violations are observed at Gen.~\#382, Gen.~\#126, Gen.~\#115, Gen.~\#452, and Gen.~\#395. After SRR recovery, all listed generators satisfy their reactive capability constraints. Several heavily violated generators are driven to their reactive upper boundaries, e.g., Gen.~\#94 to 272.3~MVar, Gen.~\#327 to 35.7~MVar, and Gen.~\#246 to 576.8~MVar, while Gen.~\#452 is moved inside its feasible interval to 251.2~MVar. This indicates that SRR can redistribute reactive support across the network while maintaining consistency with the AC power flow equations.

Finally, Fig.~\ref{fig_pl} illustrates the effect on overloaded branches in terms of apparent power. The initial AC-feasible operating point violates several apparent branch flow limits, with the most critical violations on Branch~\#3584 and Branch~\#3587. Their initial apparent powers are 2149.8~MVA and 2190.9~MVA, exceeding the corresponding limits by about 668.8~MVA and 479.9~MVA, respectively. Branch~\#3334 also carries 1349.2~MVA against a limit of 1119.0~MVA. Additional overloads occur on Branch~\#3340, Branch~\#3559, Branch~\#3734, Branch~\#3343, and Branch~\#3410. After SRR recovery, all listed apparent branch powers are brought back within their admissible ranges. The most severe overloads are not merely clipped at the boundary but substantially relieved: Branch~\#3584 is reduced to 1035.9~MVA, Branch~\#3587 to 1052.0~MVA, and Branch~\#3334 to 449.7~MVA.

Taken together, these results demonstrate that the proposed two-stage recovery framework can coordinate adjustments in voltages, generator reactive powers, and apparent branch powers to eliminate all security violations and produce secure AC operating points without unnecessary corrections beyond the admissible ranges.
\section{Conclusions}

This paper addresses the challenge of efficiently obtaining secure AC operating points for operational simulation in large-scale systems. A two-stage recovery framework is proposed to convert given DC solutions into secure AC operating points that simultaneously satisfy both the nonlinear AC power flow equations and security constraints. In the first stage, an AC-feasibility recovery model converts DC solutions to AC-feasible operating points that satisfy the power flow equations. In the second stage, a secure-region recovery model steers the AC-feasible operating points back into the secure operating region by evolving them within the power flow manifold, thereby obtaining secure AC operating points. The proposed framework is theoretically supported by a rigorous descent guarantee. Extensive numerical experiments conducted on systems ranging from 24 to 3012 buses demonstrate that the proposed method reliably obtains secure AC operating points while achieving significant computational efficiency, confirming that the two-stage recovery framework is robust and effective for practical applications.

\bibliography{refs}
\end{document}